%% file: main.tex
\documentclass{article}

\usepackage{microtype}
\usepackage{graphicx}
\usepackage{subcaption}
\usepackage{booktabs}
\usepackage{multirow}

\PassOptionsToPackage{hyphens}{url}
\usepackage{hyperref}
\expandafter\def\expandafter\UrlBreaks\expandafter{\UrlBreaks\do\a\do\b\do\c\do\d\do\e\do\f\do\g\do\h\do\i\do\j\do\k\do\l\do\m\do\n\do\o\do\p\do\q\do\r\do\s\do\t\do\u\do\v\do\w\do\x\do\y\do\z\do\0\do\1\do\2\do\3\do\4\do\5\do\6\do\7\do\8\do\9\do\-\do\_}

\usepackage[preprint]{icml2027}
\hypersetup{pdfsubject={}}
\makeatletter
\ifdefined\ispreprint
\renewcommand{\printAffiliationsAndNotice}[1]{\global\icml@noticeprintedtrue%
  \stepcounter{@affiliationcounter}%
  {\let\thefootnote\relax\footnotetext{\hspace*{-\footnotesep}\ificmlshowauthors #1\fi%
      \forloop{@affilnum}{1}{\value{@affilnum} < \value{@affiliationcounter}}{%
        \textsuperscript{\arabic{@affilnum}}\ifcsname @affilname\the@affilnum\endcsname%
          \csname @affilname\the@affilnum\endcsname%
        \fi%
        \ifnum\numexpr\value{@affilnum}+1\relax<\value{@affiliationcounter}, \fi%
      }.%
      \ifdefined\icmlcorrespondingauthor@text
        \ Correspondence to: \icmlcorrespondingauthor@text.%
      \fi
    }%
  }%
}
\fi
\makeatother

\usepackage{amsmath}
\usepackage{amssymb}
\usepackage{mathtools}
\usepackage{amsthm}

\usepackage[capitalize,noabbrev]{cleveref}
\crefformat{section}{\S#2#1#3}
\Crefformat{section}{\S#2#1#3}
\crefformat{subsection}{\S#2#1#3}
\Crefformat{subsection}{\S#2#1#3}
\crefformat{subsubsection}{\S#2#1#3}
\Crefformat{subsubsection}{\S#2#1#3}
\crefmultiformat{section}{\S#2#1#3}{ and~\S#2#1#3}{, \S#2#1#3}{, and~\S#2#1#3}
\Crefmultiformat{section}{\S#2#1#3}{ and~\S#2#1#3}{, \S#2#1#3}{, and~\S#2#1#3}
\crefmultiformat{subsection}{\S#2#1#3}{ and~\S#2#1#3}{, \S#2#1#3}{, and~\S#2#1#3}
\Crefmultiformat{subsection}{\S#2#1#3}{ and~\S#2#1#3}{, \S#2#1#3}{, and~\S#2#1#3}
\crefformat{appendix}{Appendix~#2#1#3}
\Crefformat{appendix}{Appendix~#2#1#3}
\crefmultiformat{appendix}{Appendices~#2#1#3}{ and~#2#1#3}{, #2#1#3}{, and~#2#1#3}
\Crefmultiformat{appendix}{Appendices~#2#1#3}{ and~#2#1#3}{, #2#1#3}{, and~#2#1#3}

\theoremstyle{plain}

\theoremstyle{definition}

\theoremstyle{remark}

\usepackage[disable,textsize=tiny]{todonotes}

\icmltitlerunning{Architecture-aware Kimi Delta Attention Inference on AMX CPUs}

\begin{document}

\twocolumn[
  \icmltitle{Architecture-aware Kimi Delta Attention Inference on AMX CPUs}

  \icmlsetsymbol{equal}{*}

  \begin{icmlauthorlist}
    \icmlauthor{Yukun Zhou}{hkust}
    \icmlauthor{Yiming Qiao}{thu}
    \icmlauthor{Guangxin He}{hkust}
  \end{icmlauthorlist}

  \icmlaffiliation{hkust}{The Hong Kong University of Science and Technology}
  \icmlaffiliation{thu}{Tsinghua University}
  \icmlcorrespondingauthor{Yukun Zhou}{yzhoufw@connect.ust.hk}
  \icmlcorrespondingauthor{Yiming Qiao}{qiaoym21@mails.tsinghua.edu.cn}
  \icmlcorrespondingauthor{Guangxin He}{gheaf@connect.ust.hk}

  \icmlkeywords{Kimi Delta Attention, Intel AMX, Linear Attention, CPU LLM Inference}

  \vskip 0.3in
]

\printAffiliationsAndNotice{}

\begin{abstract}
  \input{sections/00_abstract}
\end{abstract}

\input{sections/01_introduction}
\input{sections/02_background_and_model}
\input{sections/03_inefficiency_analysis}
\input{sections/03_design}
\input{sections/04_evaluation}
\input{sections/05_related_work}
\input{sections/06_conclusion}

\bibliography{references}
\bibliographystyle{icml2027}

\newpage
\appendix
\onecolumn
\crefalias{section}{appendix}
\crefalias{subsection}{appendix}
\numberwithin{figure}{section}
\numberwithin{table}{section}

\input{sections/99_appendix}

\end{document}

%% file: sections/00_abstract.tex
Contemporary CPUs equipped with Intel Advanced Matrix Extensions (AMX) bring substantial matrix compute to LLM inference, while Kimi Delta Attention (KDA), a delta-rule linear-attention mechanism, is rapidly gaining adoption in production models.
Yet existing KDA inference kernels target GPUs exclusively, and directly porting GPU kernel designs onto AMX CPUs suffers severe latency overhead across both prefill and decode.
Through analytical modeling and profiling, we identify three GPU-to-CPU architectural inversions behind this gap: a prefill compute tax from explicit matrix inversion, a prefill memory tax from off-chip inter-chunk staging, and a decode barrier tax from intra-head slicing.
Therefore, we redesign KDA inference kernels for AMX CPUs around whole-head locality in each core's private L2 cache, combining head-owned chunk-serial recurrence and sync-free value-dimension parallelism for prefill with fused sequential whole-head execution for decode.
On Kimi Linear 48B-A3B across 64 Xeon AMX cores, our kernels achieve $2.66\text{--}3.21\times$ prefill-kernel and $1.17\text{--}1.59\times$ decode-kernel speedups over GPU-flow CPU baselines.

%% file: sections/01_introduction.tex
\section{Introduction}
\label{sec:intro}

The rapid rise of large language models (LLMs) has spurred simultaneous innovation in hardware architectures and model algorithms toward more efficient inference.
On the hardware side, modern CPUs such as Intel Xeon Granite Rapids integrate dedicated matrix engines, Intel Advanced Matrix Extensions (AMX), into every core~\cite{intel2022amx,intel2025amxrate}; a 64-core Xeon AMX configuration delivers $209.7\,\text{TFLOPS}$ of dense BF16 compute, exceeding an NVIDIA H20 ($148\,\text{TFLOPS}$)~\cite{chen2026chorus} and making AMX CPUs a compelling platform for LLM inference~\cite{song2024powerinfer,jiang2025neo,chen2025ktransformers,chen2026chorus,ryu2026infamax}.
On the algorithmic side, Kimi Delta Attention (KDA), a delta-rule linear-attention variant~\cite{katharopoulos2020linear,yang2024gla,yang2024deltanet,yang2025gdn}, is rapidly adopted in production models such as Kimi Linear 48B-A3B and Kimi-K3~\cite{kimi2025linear,moonshot2026kimik3}.
Yet existing AMX CPU inference systems focus overwhelmingly on softmax attention, whereas production KDA kernels target GPUs~\cite{fla2026,sglang2026fla,moonshot2026flashkda}.

Therefore, in this paper, we focus on enabling efficient KDA inference on AMX CPUs.
However, directly porting existing GPU KDA kernels onto AMX CPUs performs poorly: in Kimi Linear 48B-A3B (\Cref{sec:analysis}), the ported 8K prefill core accounts for $26.8\%$ of measured layer latency for only $2.5\%$ of theoretical FLOPs, and the decode operator consumes up to $6.4\%$ of layer latency for under $2\%$ of theoretical FLOPs.
This mismatch motivates our central question:
\begin{center}
\vspace{-4pt}
\itshape
How should we redesign the KDA inference kernel to align with the architecture of AMX CPUs?
\vspace{-4pt}
\end{center}

\begin{figure*}[t]
  \centering
  \includegraphics[width=\textwidth]{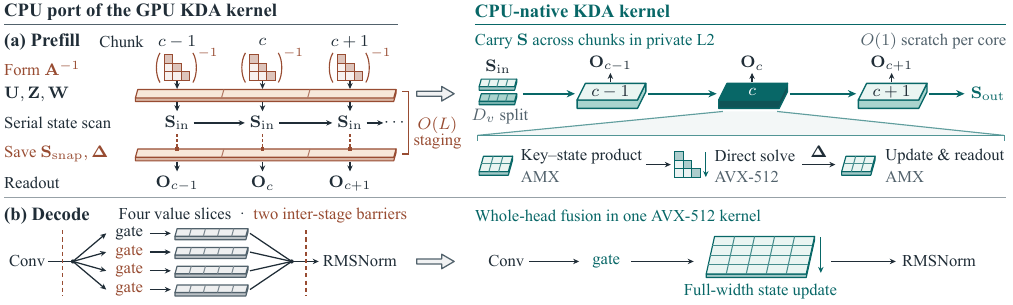}
  \vspace{-6pt}
  \caption{Overview of KDA inference dataflows on AMX CPUs, contrasting the ported GPU design (left, \Cref{sec:analysis}) against our CPU-native redesign (right, \Cref{sec:design}). (a)~\emph{Prefill}: instead of inverting per-chunk triangular matrices ($\mathbf{A}^{-1}$) and staging $O(L)$ intermediates ($\mathbf{U}, \mathbf{Z}, \mathbf{W}, \mathbf{S}_{\text{snap}}, \boldsymbol{\Delta}$) across three global stages, each core carries state $\mathbf{S}$ across chunks inside private L2 with $O(1)$ scratch, coupling AMX matrix updates with AVX-512 direct solving and sync-free $D_v$ splitting. (b)~\emph{Decode}: instead of slicing each head into four blocks separated by two global barriers and duplicated gating, we fuse convolution, gating, full-width state update, and RMSNorm into one barrier-free AVX-512 kernel per head.}
  \label{fig:dataflow}
\end{figure*}

To answer this question, we first dissect production GPU KDA kernels~\cite{fla2026,sglang2026fla} via analytical modeling and empirical profiling on a 64-core Xeon AMX server (\Cref{sec:analysis}).
Although KDA maintains a small fixed state independently per head, GPU kernels aggressively break head boundaries across prefill and decode to feed thousands of warps, relying on high-bandwidth HBM and microsecond hardware launches; on AMX CPUs (tens of cores with $2\,\text{MiB}$ private L2 caches, lower DDR5 bandwidth, and software barriers), we show that this design inverts into three taxes (\Cref{fig:dataflow}, left):
\underline{\emph{(i)~Prefill compute tax}}: to parallelize single-request prefill across chunks, GPU kernels add explicit matrix inversions whose $2.1\text{--}3.1\times$ compute overhead exceeds the $\le 2\times$ occupancy ceiling on 64 CPU cores, causing a net slowdown ($33.2\%$ of 8K core time).
\underline{\emph{(ii)~Prefill memory tax}}: decoupling those parallel stages forces sequence-linear off-chip staging (hundreds of megabytes of intermediates and state snapshots at 4K--8K); cheap on HBM, this traffic overflows CPU L2/L3 caches onto DDR5 and inflates separated state update and readout to $42.9\%$ of core time.
\underline{\emph{(iii)~Decode barrier tax}}: in batched decode, GPU kernels slice each head across three separated kernels for higher SM occupancy; on 64 CPU cores, whole-head execution already saturates the chip across typical batches (and slicing a single request hurts latency), turning extra software barriers and duplicated per-head work into pure overhead.

To eliminate all three taxes, we redesign KDA around a unified CPU-native principle (\Cref{fig:dataflow}, right; \Cref{sec:design}): keeping each head's execution inside one core's $2\,\text{MiB}$ private L2 cache and exposing parallelism only along synchronization-free dimensions matched to coarse-grained CPU core counts.
For prefill, we replace the GPU chunk graph with two core mechanisms:
\underline{\emph{(i)~Head-owned chunk-serial recurrence}} restores per-head ownership in private L2, replacing explicit matrix inversion and off-chip staging with direct AVX-512 register-resident triangular solving, fused SIMD-to-AMX operand production into L1D, and bounded L2 prepare/consume windows, simultaneously removing the prefill compute and memory taxes.
\underline{\emph{(ii)~Sync-free value-dimension parallelism}} resolves single-request core underutilization without reviving inter-chunk inversion by partitioning each head's independent value rows across two workers with private L2 preparation buffers, doubling concurrency with zero cross-core synchronization.
For batched decode, \underline{\emph{(iii)~Fused and sequential whole-head execution}} cancels intra-head slicing and vertically fuses short convolution, gating and normalization, AVX-512 row-resident recurrence, and full-width gated RMSNorm into a single parallel region, eliminating the extra software barriers, duplicated preparation, and cross-kernel staging of GPU decode.

We evaluate our kernels in full-model CPU serving of Kimi Linear 48B-A3B on 64 Xeon AMX cores against clean, fully vectorized GPU-flow CPU baselines with $100\%$ output-token parity (\Cref{sec:eval}).
Across $1\text{K}\text{--}32\text{K}$ single-request prefill, our design achieves $2.66\text{--}3.21\times$ KDA kernel speedup ($2.94\times$ GM) and $1.14\text{--}1.28\times$ decoder-layer speedup ($1.23\times$ GM; $1.11\text{--}1.18\times$ end-to-end TTFT).
Across batched decode (batch sizes $1\text{--}16$), our fused whole-head kernel delivers $1.17\text{--}1.59\times$ decode-kernel speedup ($1.33\times$ GM), while representative decoder-layer speedup remains near unity ($1.002\text{--}1.012\times$), consistent with the C++ kernel's $2.26\%\text{--}2.85\%$ share of decode-layer time.

%% file: sections/02_background_and_model.tex
\section{Preliminaries}
\label{sec:background}

\subsection{Kimi Delta Attention}
\label{sec:kda-math}

\textbf{From softmax attention to linear attention.}
For a length-$L$ sequence with per-head queries $\mathbf{Q}$, keys $\mathbf{K} \in \mathbb{R}^{L \times D_k}$, and values $\mathbf{V} \in \mathbb{R}^{L \times D_v}$, softmax attention computes $\mathbf{O} = \operatorname{softmax}(\mathbf{Q}\mathbf{K}^\top / \sqrt{D_k})\,\mathbf{V} \in \mathbb{R}^{L \times D_v}$~\cite{vaswani2017attention}, requiring an $O(L)$ KV cache and $O(L^2)$ prefill work.
Linear attention~\cite{katharopoulos2020linear} removes the softmax to compress sequence history into a fixed-size per-head state $\mathbf{S}_t \in \mathbb{R}^{D_v \times D_k}$ ($\mathbf{S}_0{=}\mathbf{0}$).
In Kimi Delta Attention (KDA)~\cite{kimi2025linear}, each token $t$ with $(\mathbf{q}_t, \mathbf{k}_t, \mathbf{v}_t)$ updates $\mathbf{S}_t$ from $\mathbf{S}_{t-1}$ and produces the $t$-th output $\mathbf{o}_t \in \mathbb{R}^{D_v}$ via
\begin{equation}
  \mathbf{S}_t = \mathcal{F}_t(\mathbf{S}_{t-1}) + \boldsymbol{\delta}_t \mathbf{k}_t^\top, \qquad \mathbf{o}_t = \mathbf{S}_t \mathbf{q}_t. \label{eq:kda-step1}
\end{equation}
This linear recurrence lowers prefill work to $O(L)$, caps per-head memory at a constant $O(D_v D_k)$ ($64\,\text{KiB}$ in FP32 at $D{=}D_k{=}D_v{=}128$, or $2\,\text{MiB}$/layer/request across $H{=}32$ heads), and runs decode ($L{=}1$) in constant $O(D_k D_v)$ compute and state traffic, independent of context length $L$.

\textbf{Forgetting and delta-rule update.}
To keep this fixed-size state from saturating over long sequences~\cite{schlag2021fastweights,yang2024gla,yang2024deltanet,yang2025gdn}, KDA defines the linear forgetting map $\mathcal{F}_t$ and write residual $\boldsymbol{\delta}_t$ in \Cref{eq:kda-step1} as
\begin{equation}
  \mathcal{F}_t(\mathbf{S}) = \mathbf{S}\operatorname{diag}(\boldsymbol{\alpha}_t), \quad \boldsymbol{\delta}_t = \beta_t\!\left(\mathbf{v}_t - \mathcal{F}_t(\mathbf{S}_{t-1})\mathbf{k}_t\right). \label{eq:kda-step2}
\end{equation}
Here the channel-wise decay gate $\boldsymbol{\alpha}_t \in [0,1]^{D_k}$ fades stale information in $\mathbf{S}_{t-1}$ at per-channel rates, while the delta-rule residual $\boldsymbol{\delta}_t \in \mathbb{R}^{D_v}$, scaled by scalar write strength $\beta_t \in [0,1]$, compares $\mathbf{v}_t$ against what the decayed state already predicts for $\mathbf{k}_t$ and writes only the residual error.

\textbf{Complete KDA computation.}
Between the standard QKV and output projections, a KDA layer~\cite{kimi2025linear} executes four per-head stages (\Cref{app:chunk-deriv}):
(1)~a causal short convolution that mixes immediate neighbors so the finite state can focus on long-range memory;
(2)~gating and $L_2$ normalization of $\mathbf{q}_t, \mathbf{k}_t$ to produce $\boldsymbol{\alpha}_t, \beta_t$ and stabilize updates;
(3)~the KDA recurrence (\Cref{eq:kda-step1,eq:kda-step2}) updating the $64\,\text{KiB}$ state $\mathbf{S}$; and
(4)~a full-width gated RMSNorm across all $D_v$ channels to stabilize outputs without softmax.

\textbf{Implications for kernel design.}
Across a batch of $B$ requests, all four stages are independent across the $B H$ heads (e.g., $32B$ heads at $H{=}32$).
During prefill ($L{>}1$), the surrounding stages operate locally across tokens, whereas stepping the recurrence token by token performs strictly sequential, low-arithmetic-intensity vector updates that underutilize matrix engines while exposing $B H$ concurrent head tasks.
During decode ($L{=}1$), each step executes all four stages on a single token, exposing $B H$ lightweight vector tasks whose surrounding stages rival the recurrence in cost.
Whether $B H$ head-level tasks saturate the hardware depends on the processor's concurrency scale, shaping how GPU (\Cref{sec:analysis}) and AMX CPU (\Cref{sec:design}) kernels are structured.

\subsection{AMX CPUs vs.\ GPUs}
\label{sec:amx-vs-gpu}

\textbf{Inverted hardware geometry.}
AMX CPUs, which often sit at just $6\text{--}10\%$ utilization on GPU-cluster hosts~\cite{chen2026chorus}, invert almost every hardware ratio assumed by GPU kernels (\Cref{tab:hw-contrast}).
On our 120-core Intel Xeon 6982P-C (single OS NUMA node, 64 bound inference cores at $3.2\,\text{GHz}$; \citealp{chen2026chorus}), each heavyweight core pairs out-of-order control and 32 AVX-512 ZMM registers ($2\,\text{KiB}$) with an AMX matrix engine (8 tiles, $8\,\text{KiB}$, $1{,}024\,\text{BF16 FLOP/cycle/core}$, or $209.7\,\text{TFLOPS}$ across 64 cores), backed by a $48\,\text{KiB}$ 12-way L1D, a $2\,\text{MiB}$ private L2, and a $504\,\text{MiB}$ aggregate L3~\cite{intel2022amx,intel2025amxrate}.
Because ZMM vector registers and AMX tiles are separate banks, operands exchange through L1D loads and stores in paired-BF16 (VNNI) layout~\cite{intel2024optimization}, while host DDR5 ($768\,\text{GB}$, $825\,\text{GB/s}$ peak, $\sim 700\text{--}800\,\text{GB/s}$ sustained; \citealp{chen2026chorus}) delivers $\sim 4\times$ lower bandwidth than H100 HBM3 and cross-thread boundaries rely on software OpenMP barriers rather than hardware launches.

\begin{table}[t]
\centering\scriptsize
\setlength{\tabcolsep}{3.0pt}
\caption{Hardware contrast: H100 SXM GPU vs.\ our 64-core Xeon 6982P-C AMX setup (single OS NUMA node).}
\label{tab:hw-contrast}
\begin{tabular}{@{}lll@{}}
\toprule
Dimension & GPU (H100 SXM) & AMX CPU (Xeon 6982P-C) \\
\midrule
Parallel units & 132 SMs / $\le 8{,}448$ warps & 64 bound cores \\
Private SRAM & $\le 228\,\text{KiB}$/SM (shared) & $48\,\text{KiB}$ L1D + $\mathbf{2\,\text{MiB}}$ L2 \\
Shared cache & $50\,\text{MiB}$ L2 & $504\,\text{MiB}$ aggregate L3 \\
Matrix--vector & Unified reg/SMEM & Decoupled ZMM \& $8\,\text{KiB}$ TMM \\
Memory BW & $3.35\,\text{TB/s}$ HBM3 & $825\,\text{GB/s}$ DDR5 (peak) \\
Stage boundary & $\sim 2\,\mu\text{s}$ HW launch & Software OpenMP barrier \\
\bottomrule
\end{tabular}
\end{table}

\textbf{Implications for kernel design.}
Whereas GPUs trade extra compute, kernel launches, and HBM staging to saturate thousands of warps, AMX CPUs impose three microarchitectural principles on KDA kernels:
\underline{\emph{(P1)~Private-L2 locality and barrier avoidance}}: tens of cores are already well matched to $B H$ heads, while $2\,\text{MiB}$ private L2 caches, lower DDR5 bandwidth, and software barriers favor keeping persistent states and scratch local to one core without off-chip staging or cross-core synchronization;
\underline{\emph{(P2)~L1D-mediated ZMM--AMX coupling}}: because AVX-512 ZMM registers and AMX tiles occupy separate banks bridged via L1D in paired-BF16 VNNI layout, kernels must minimize vector--matrix handoffs and avoid standalone repacking passes; and
\underline{\emph{(P3)~Conflict-free L1D tiling}}: because the $48\,\text{KiB}$ 12-way L1D concurrently stages active vector operands and AMX transfers, active tiles must fit comfortably within L1D ways without interleaving incompatible phase footprints across L1/L2.

%% file: sections/03_inefficiency_analysis.tex
\section{Rethinking GPU KDA Kernels on CPUs}
\label{sec:analysis}
\label{sec:models}
\label{sec:gpu-kernels}

To feed Tensor Cores across GPU SMs, production GPU KDA kernels~\cite{fla2026,sglang2026fla} break head boundaries across prefill and decode (\Cref{fig:dataflow}, left), trading extra compute, global synchronization, and HBM staging for massive concurrency; on AMX CPUs, however, these choices invert.
Below, we dissect three GPU designs via their mechanism, an analytical model explaining why each works on GPUs, and its AMX CPU inversion (derivations in \Cref{app:chunk-deriv}).
Since serving engines normally run prefill requests serially (e.g., SGLang's prefill-first schedule), \Cref{sec:analysis-tax,sec:analysis-mem} analyze single-request prefill ($B{=}1$; batching only adds heads and further favors CPU head-level execution), whereas \Cref{sec:analysis-decode} models batched decode ($B{\ge}1$).

\subsection{Prefill I: Compute Tax from Expanded Parallelism}
\label{sec:analysis-tax}

\textbf{GPU design: matrix inversion for inter-chunk parallelism.}
To amortize state loads on matrix engines, prefill partitions each sequence into chunks of $m \le C$ tokens (chunk size $C$, default $C{=}64$): once a chunk's $m$ stacked state writes $\boldsymbol{\Delta}$ (rows $\boldsymbol{\delta}_1^\top,\dots,\boldsymbol{\delta}_m^\top$) are known, both outgoing state $\mathbf{S}_{\text{out}}$ and chunk outputs $\mathbf{O}_c$ run as dense GEMMs from incoming state $\mathbf{S}_{\text{in}}$ and pre-kernel matrices $\mathcal{F}_c, \mathbf{W}, \bar{\mathbf{Q}}, \mathbf{A}_{\text{qk}}$ (chunk decay, end-decayed keys, start-decayed queries, causal QK scores; \citealp{yang2024deltanet,kimi2025linear}):
\begin{equation}
  \mathbf{S}_{\text{out}} = \mathcal{F}_c(\mathbf{S}_{\text{in}}) + \boldsymbol{\Delta}^\top \mathbf{W}, \quad
  \mathbf{O}_c = \bar{\mathbf{Q}}\mathbf{S}_{\text{in}}^\top + \mathbf{A}_{\text{qk}}\boldsymbol{\Delta}.
  \label{eq:chunk-target}
\end{equation}

Unrolling \Cref{eq:kda-step2} expresses each write $\boldsymbol{\delta}_r^\top$ as an entry-state residual $\mathbf{r}_r^\top = \beta_r(\mathbf{v}_r^\top - \bar{\mathbf{k}}_r^\top \mathbf{S}_{\text{in}}^\top)$ (with start-decayed key $\bar{\mathbf{k}}_r$) minus earlier writes weighted by pre-kernel key--key couplings $A_{r,j}$ ($j{<}r$):
\begin{equation}
  \boldsymbol{\delta}_r^\top = \mathbf{r}_r^\top - \sum_{j<r} A_{r,j}\,\boldsymbol{\delta}_j^\top, \qquad r = 1,\dots,m.
  \label{eq:chunk-fwd}
\end{equation}
While all $m$ residuals $\mathbf{r}_r^\top$ batch into a dense GEMM ($\bar{\mathbf{K}}\mathbf{S}_{\text{in}}^\top$), solving $\boldsymbol{\delta}_r^\top$ in \Cref{eq:chunk-fwd} imposes an \emph{intra-chunk serial} solve over $r{=}1,\dots,m$ due to earlier writes $\boldsymbol{\delta}_{j<r}^\top$.

Although this direct path keeps all heavy chunk work (\Cref{eq:chunk-target} and $\bar{\mathbf{K}}\mathbf{S}_{\text{in}}^\top$) in dense GEMMs, its \emph{inter-chunk serial} dependency through $\mathbf{S}_{\text{in}}$ caps concurrency at $H$ heads, far short of saturating GPU SMs (and the intra-chunk serial solve underutilizes Tensor Cores).
To parallelize across all $N_c = \lceil L/C \rceil$ chunks, GPU kernels move the earlier-write sum in \Cref{eq:chunk-fwd} to the left-hand side and stack all $m$ rows into the unit lower-triangular system $\mathbf{A}\boldsymbol{\Delta} = \mathbf{D}_\beta(\mathbf{V}_c - \bar{\mathbf{K}}\mathbf{S}_{\text{in}}^\top)$ (diagonal $1$, lower entries $A_{r,j}$, diagonal write strengths $\mathbf{D}_\beta$, chunk values $\mathbf{V}_c$), explicitly compute $\mathbf{A}^{-1}$, and split the right-hand side to isolate the minimal inter-chunk dependence on $\mathbf{S}_{\text{in}}$:
\begin{equation}
  \boldsymbol{\Delta} = \underbrace{\mathbf{A}^{-1}(\mathbf{D}_\beta \mathbf{V}_c)}_{\mathbf{U}} - \underbrace{\mathbf{A}^{-1}(\mathbf{D}_\beta \bar{\mathbf{K}})}_{\mathbf{Z}}\,\mathbf{S}_{\text{in}}^\top.
  \label{eq:gpu-wy}
\end{equation}
This removes the intra-chunk serial solve and lets GPUs compute $\mathbf{A}^{-1}, \mathbf{U}, \mathbf{Z}$ in parallel across all $N_c$ chunks, expanding concurrency from $H$ heads to $H N_c$ chunks.

\textbf{Analytical model.}
Matrix inversion (\Cref{eq:gpu-wy}) trades extra compute for higher parallelism: it parallelizes the $\mathbf{S}_{\text{in}}$-independent chunk preparation effort $E_{\text{par}}$ (forming $\mathbf{A}, \mathbf{A}_{\text{qk}}, \mathbf{W}, \bar{\mathbf{Q}}, \bar{\mathbf{K}}$, dominated by the two triangular Gram matrices $\mathbf{A}, \mathbf{A}_{\text{qk}}$) at the cost of extra effort $\Delta E_{\text{inv}}$ ($\mathbf{A}^{-1}$ plus $\mathbf{U}, \mathbf{Z}$).
Counting leading FLOPs per chunk ($1\,\text{MAC}{=}2\,\text{FLOPs}$),
\begin{equation}
  E_{\text{par}} \approx 2 C^2 D_k, \qquad
  \Delta E_{\text{inv}} \approx \tfrac{1}{3}C^3 + \gamma C^2(D_k{+}D_v),
  \label{eq:tax-flops}
\end{equation}
where $\gamma \in [1, 2]$ spans triangular ($\gamma{=}1$) to dense Tensor-Core ($\gamma{=}2$) matmuls for $\mathbf{U}, \mathbf{Z}$.
Because the inter-chunk serial dependency through $\mathbf{S}_{\text{in}}$ remains under both designs, matrix inversion lowers latency only if parallelizing $E_{\text{par}}$ across chunks speeds it up by more than the extra effort added.
On hardware needing $P_{\text{eff}}$ concurrent workers for saturation, lifting parallelism from $H$ heads to $H N_c$ chunks activates $\min(H N_c, P_{\text{eff}})$ workers instead of $\min(H, P_{\text{eff}})$, giving the break-even condition:
\begin{equation}
  \underbrace{\frac{\min(H N_c,\, P_{\text{eff}})}{\min(H,\, P_{\text{eff}})}}_{\text{occupancy speedup } S_{\text{occ}}} \;>\; \underbrace{1 + \frac{\Delta E_{\text{inv}}}{E_{\text{par}}}}_{\text{compute-tax factor}}.
  \label{eq:regime-cond}
\end{equation}

Plugging $C{=}64$ and $D_k{=}D_v{=}128$ into \Cref{eq:tax-flops} yields $1{+}\Delta E_{\text{inv}}/E_{\text{par}} \approx 2.1\text{--}3.1\times$.
On GPUs ($P_{\text{eff}} \sim 10^3\text{--}10^4$ warps), head-only streaming ($H{=}32$) leaves $>95\%$ of SMs idle; expanding to $H N_c$ chunks lifts active workers by $S_{\text{occ}} \sim 30\text{--}128\times$ (at $N_c{=}128$) while removing intra-chunk serial stalls, easily beating the $2.1\text{--}3.1\times$ tax.

\textbf{AMX CPU inversion.}
Plugging $P_{\text{eff}}{=}64$ Xeon cores ($H{=}32$) into \Cref{eq:regime-cond} reverses the inequality: inter-chunk parallelism doubles active cores ($S_{\text{occ}} = \min(32 N_c, 64)/32 = 2\times$), yet still falls short of the $2.1\text{--}3.1\times$ compute tax.
In effect, spending $2\times$ the cores merely to absorb added matrix-inversion work yields a net slowdown, a losing trade on CPUs (and for $P_{\text{eff}} \le H$, $S_{\text{occ}}{=}1$ turns every extra FLOP into pure overhead).
In our 8K A3B prefill profile (\Cref{sec:eval}), the KDA recurrent core takes $27.25\,\text{ms}$ per layer ($26.8\%$ of layer time for only $2.5\%$ of layer FLOPs); within this core time, matrix inversion ($4.12\,\text{ms}$) and $\mathbf{U}/\mathbf{Z}/\mathbf{W}$ prep ($5.00\,\text{ms}$) take \textbf{$33.2\%$}.

\subsection{Prefill II: Memory Tax from Inter-Chunk Staging}
\label{sec:analysis-mem}

\textbf{GPU design: HBM staging to decouple execution stages.}
Realizing the inter-chunk parallelism unlocked by \Cref{eq:gpu-wy} splits prefill across three globally synchronized stages (\Cref{fig:dataflow}a, left):
\emph{Stage~1 (Prep)} runs $H N_c$ parallel blocks to invert $\mathbf{A}$ and emit $\mathbf{U}, \mathbf{Z}, \mathbf{W}$;
\emph{Stage~2 (Scan)} consumes them per head to resolve the inter-chunk serial $\mathbf{S}_{\text{in}}$ dependency (\Cref{eq:gpu-wy}) and emits snapshots $\mathbf{S}_{\text{snap}}$ and $\boldsymbol{\Delta}$;
\emph{Stage~3 (Out)} runs $H N_c$ parallel blocks on $\mathbf{S}_{\text{snap}}$ and $\boldsymbol{\Delta}$ to produce $\mathbf{O}_c$ (\Cref{eq:chunk-target}).
Because per-SM SRAM does not persist across kernel launches and cross-chunk buffers exceed L2 capacity, GPUs must stage them in off-chip HBM.

\textbf{Analytical model.}
Whereas direct head-owned streaming reuses a constant $O(1)$ per-core footprint ($64\,\text{KiB}$ state plus local scratch), three-stage decoupling buffers sequence-linear intermediates off chip: $O(D)$ token matrices ($\mathbf{U}, \mathbf{Z}, \mathbf{W}, \boldsymbol{\Delta}$, normalized $\mathbf{Q}, \mathbf{K}$, gates), $O(C)$ intra-chunk matrices ($\mathbf{A}^{-1}, \mathbf{A}_{\text{qk}}$), and BF16 snapshots $\mathbf{S}_{\text{snap}}$ ($2 D^2/C$ bytes/token).
Over $H L$ head-tokens ($D{=}D_k{=}D_v$), staged volume and off-chip I/O time (write plus reload once $V_{\text{mat}}$ exceeds cache) scale as
\begin{equation}
  V_{\text{mat}} = \Theta\!\left(H L\!\left(D{+}C{+}\tfrac{D^2}{C}\right)\right), \quad
  T_{\text{stage}} \approx \frac{2\,V_{\text{mat}}}{\text{BW}_{\text{mem}}},
  \label{eq:vmat}
\end{equation}
where $\text{BW}_{\text{mem}}$ is off-chip bandwidth.
At $H{=}32, D{=}128, C{=}64$, BF16 snapshots alone take $2 H L D^2/C = 128\,\text{MiB}$ (8K), pushing $V_{\text{mat}}$ to $\sim 368\,\text{MB}$ (4K) and $\sim 736\,\text{MB}$ (8K), well past H100's $50\,\text{MiB}$ L2.

On an H100 ($3.35\,\text{TB/s}$ HBM3), staging $368\text{--}736\,\text{MB}$ via \Cref{eq:vmat} costs only $T_{\text{stage}} \approx 0.2\text{--}0.4\,\text{ms}$ ($C{=}64$ keeps snapshots small), making intermediate I/O minor on GPUs.
Without HBM-class bandwidth, however, the same intermediates become a severe bottleneck.

\textbf{AMX CPU inversion.}
On 64 Xeon cores ($128\,\text{MiB}$ L2, $504\,\text{MiB}$ L3, $825\,\text{GB/s}$ peak DDR5, $4\times$ below H100; \citealp{chen2026chorus}), \Cref{eq:vmat} reverses the trade.
$V_{\text{mat}}$ overflows aggregate L2 before 4K ($368\,\text{MB} > 128\,\text{MiB}$) and L3 at 8K ($736\,\text{MB} > 504\,\text{MiB}$), inflating $T_{\text{stage}}$ to $\ge 1.8\,\text{ms}$ of raw DDR5 traffic and evicting the $64\,\text{KiB}$ state that fits in one core's $2\,\text{MiB}$ L2, for no compute gain (\Cref{sec:analysis-tax}).
With ZMM and AMX exchanging via L1/L2, separate global passes also force repeated FP32$\leftrightarrow$BF16 repacking.
In our 8K profile (\Cref{sec:eval}), Stage~2 ($6.52\,\text{ms}$) and Stage~3 ($5.19\,\text{ms}$) take \textbf{$42.9\%$} of KDA core time: both run \Cref{eq:chunk-target}'s core GEMMs, but global staging inflates them with L3/DDR5 reloads, snapshot writes, and repacking.

\subsection{Decode: Barrier Tax from Intra-Head Slicing}
\label{sec:analysis-decode}

\textbf{GPU design: intra-head slicing across three kernels.}
Decode ($L{=}1$) batches $B$ requests and executes all four stages of \Cref{sec:kda-math} on a single token without chunking, exposing only $B H$ independent heads at whole-head granularity.
To raise SM occupancy beyond $B H$, GPU decode adopts a fixed three-kernel pipeline built around slicing the recurrence along $D_v$ (\Cref{fig:dataflow}b, left):
\emph{Kernel~1} runs short convolution at $B H$-head scope (without state slicing) and writes convolved vectors to global memory;
\emph{Kernel~2} is the sole stage that expands parallelism beyond $B H$, splitting each head's $D_v{=}128$ state into $K{=}4$ slices of $B_V{=}32$ rows to launch $K B H$ concurrent thread blocks, which forces every slice to duplicate the head's gating and $L_2$ normalization ($K\times$ redundant prep);
\emph{Kernel~3} executes gated RMSNorm back at $B H$ whole-head scope, since its full-$D_v$ reduction cannot run barrier-free across Kernel~2's independent slices.
Pushing Kernel~2's concurrency to $K B H$ thus locks in three kernels, two global barriers, and intermediate staging at every step.

\textbf{Analytical model.}
Relative to a single-region whole-head execution ($K{=}1$) that keeps intermediates in registers ($T_{\text{reg}}$), GPU's three-kernel, $K$-slice schedule stages vectors through memory ($T_{\text{buf}}$) and adds per-step overhead
\begin{equation}
  \Delta T_{\text{dec}} = \underbrace{2\,\tau_{\text{sync}}(P)}_{\text{two extra barriers}} + \underbrace{(K{-}1)\,T_{\text{prep}}}_{\text{duplicated prep}} + \underbrace{(T_{\text{buf}} - T_{\text{reg}})}_{\text{stage buffers}},
  \label{eq:dec-delta}
\end{equation}
where $\tau_{\text{sync}}(P)$ is per-barrier latency across $P$ workers and $T_{\text{prep}}$ is per-head gating and normalization time (repeated $K\times$, adding $(K{-}1)T_{\text{prep}}$ directly to latency once workers saturate).
Slicing pays off only when lifting Kernel~2's active workers from $\min(B H, P_{\text{eff}})$ to $\min(K B H, P_{\text{eff}})$ saves more state transfer than $\Delta T_{\text{dec}}$.

On GPUs, hardware kernel launches are cheap ($\tau_{\text{sync}} \approx 2\,\mu\text{s}$), and at small batches ($B H \ll P_{\text{eff}}$) setting $K{=}4$ quadruples SM occupancy on the memory-bound state update, easily amortizing $\Delta T_{\text{dec}}$.
When $B H$ already nears the worker count and synchronization relies on software barriers, however, $\Delta T_{\text{dec}}$ becomes pure overhead.

\textbf{AMX CPU inversion.}
On 64 Xeon cores ($H{=}32$), GPU's slicing trade-off collapses on both sides of \Cref{eq:dec-delta}.
First, the occupancy gain disappears: for any batch $B \ge 2$, whole-head execution ($K{=}1$) already exposes $B H \ge 64$ independent heads to saturate all 64 cores, leaving zero concurrency benefit from $K{=}4$ slicing; even at $B{=}1$ ($H{=}32$), extra slices fail to offset $\Delta T_{\text{dec}}$.
Second, $\Delta T_{\text{dec}}$ is large relative to the intrinsic per-step work: updating each head's $64\,\text{KiB}$ state is a brief memory pass lasting only tens of microseconds, against which two CPU software barriers, $4\times$ duplicated prep, and cross-kernel staging become a major fraction of operator latency.
Consequently, porting the three-kernel, $K{=}4$ GPU pipeline inflates KDA decode kernel latency by $1.17\text{--}1.59\times$ in cold-cache full-model serving, peaking at $B{=}2$ (\Cref{sec:eval}).

%% file: sections/03_design.tex
\section{AMX-Native KDA Kernel Design}
\label{sec:design}

\Cref{sec:analysis} showed that GPU KDA kernels break per-head boundaries to expose warp concurrency, incurring a $2.1\text{--}3.1\times$ matrix-inversion compute tax, hundreds of megabytes of off-chip staging, and repeated software barriers on CPUs.
We invert this paradigm around one CPU-native principle (\Cref{fig:dataflow}, right): \emph{keep each head inside one core's $2\,\text{MiB}$ private L2 and expose parallelism only along synchronization-free dimensions matched to coarse-grained CPU core counts}.
Following the three microarchitectural principles in \Cref{sec:amx-vs-gpu} (P1--P3), we design a chunk-serial prefill backbone (\Cref{sec:design-prefill}), an incremental value-parallel extension for low-concurrency prefill (\Cref{sec:design-valpar}), and a fused sequential decode kernel (\Cref{sec:design-decode}); low-level microkernel details appear in \Cref{app:impl}.

\subsection{Prefill I: Head-Owned Chunk-Serial Recurrence}
\label{sec:design-prefill}

\textbf{Macro dataflow blueprint.}
To remove GPU's prefill compute and memory taxes simultaneously (\Cref{sec:analysis-tax,sec:analysis-mem}), we replace the three-stage inter-chunk graph with \emph{head-owned chunk-serial recurrence} (\Cref{fig:dataflow}a, right).
Guided by P1, each physical core owns one head's persistent $64\,\text{KiB}$ FP32 state $\mathbf{S}$ inside its private L2 and steps sequentially across chunks via the direct recurrence of \Cref{eq:chunk-target,eq:chunk-fwd}.
This single dataflow shift abolishes explicit matrix inversion $\mathbf{A}^{-1}$, $\mathbf{U}/\mathbf{Z}$ recomputation, and all off-chip snapshots $\mathbf{S}_{\text{snap}}$, collapsing staging volume $V_{\text{mat}}$ (\Cref{eq:vmat}) from $O(L)$ ($\sim 368\text{--}736\,\text{MB}$ at 4K--8K) to an $O(1)$ per-core scratch budget.
Within each core, every chunk cycles through three local phases: chunk preparation and direct solving on AVX-512, followed by dense state update and readout on AMX.

Eliminating GPU taxes, however, is only half the problem: executing this mixed vector--matrix loop at high speed on a single AMX core requires solving three challenges moving outward from registers to the SIMD--AMX boundary (P2) and private L1/L2 caches (P3).

\textbf{Register-resident direct solve.}
Dropping $\mathbf{A}^{-1}$ requires solving the $C$ rows of \Cref{eq:chunk-fwd} sequentially, since each row $\boldsymbol{\delta}_r^\top$ depends on earlier rows $\boldsymbol{\delta}_{j<r}^\top$.
Writing each partial row to memory and reloading it creates a serial memory stall.
Although rows are sequential across $r$, all $D_v{=}128$ columns within a row are independent: we hold the active row $\boldsymbol{\delta}_r^\top$ across 8 AVX-512 ZMM registers (16 FP32 values each), broadcasting each scalar coupling $A_{r,j}$ ($j{<}r$) to accumulate updates directly in registers before storing the finished row once.
This resolves intra-chunk dependencies at register speed without reintroducing matrix inversion.

\textbf{Fused SIMD-to-AMX operand production.}
Each chunk alternates FP32 AVX-512 stages (preparation and solving) with four BF16 AMX matrix multiplications ($\bar{\mathbf{K}}\mathbf{S}^\top$, $\boldsymbol{\Delta}^\top\mathbf{W}$, $\bar{\mathbf{Q}}\mathbf{S}^\top$, $\mathbf{A}_{\text{qk}}\boldsymbol{\Delta}$).
Under P2, AVX-512 registers and AMX tiles cannot communicate directly: writing FP32 outputs to memory and running separate conversion or layout-packing passes before each AMX call wastes L1/L2 bandwidth.
Instead, our AVX-512 preparation and solve loops fuse decay scaling, BF16 conversion, and paired-BF16 VNNI packing into a single pass, writing AMX-ready operands directly into hot L1D (\Cref{app:impl}).
AMX matrix multiplications thus consume L1D-resident tiles immediately with zero standalone repacking passes.

\textbf{Cache-sized chunking and bounded L2 windows.}
Under P3, the $48\,\text{KiB}$ L1D must hold active vector operands alongside AMX transfers, yet GPU's $C{=}64$ chunk makes $\boldsymbol{\Delta}$ alone occupy $32\,\text{KiB}$ (two-thirds of L1D), crowding out $\mathbf{S}$ and AMX tiles.
Freed from snapshot pressure favoring large chunks, we tighten $C{=}64{\to}32$, halving $\boldsymbol{\Delta}$ to $16\,\text{KiB}$ (one-third of L1D) so active chunk scratch fits cleanly in L1D/L2.
Meanwhile, alternating preparation and AMX consumption on every single chunk causes cross-phase L1/L2 interference, whereas preparing the full sequence upfront restores \Cref{sec:analysis-mem}'s $O(L)$ staging.
As a locality refinement, each core groups $W{=}8$ chunks in a fixed L2 buffer ($\sim 244\,\text{KiB}$/head), preparing $W$ AMX-ready chunks before consuming them in a tight recurrence loop, isolating both phases while keeping staging $O(1)$ in sequence length.

\subsection{Prefill II: Sync-Free Value-Dimension Splitting}
\label{sec:design-valpar}

Under single-request prefill ($B{=}1$), whole-head ownership exposes only $H$ tasks (e.g., $H{=}32$), leaving cores idle whenever $H < P$, while reviving inter-chunk parallelism would reintroduce GPU's losing compute and memory taxes (\Cref{sec:analysis-tax,sec:analysis-mem}).
Instead, \Cref{eq:chunk-target,eq:chunk-fwd} are completely independent along the value dimension $D_v$: rows of $\mathbf{S}$, $\boldsymbol{\Delta}$, and $\mathbf{O}_c$ never interact across value channels, whereas key/query couplings ($\mathbf{A}, \mathbf{A}_{\text{qk}}, \bar{\mathbf{K}}, \bar{\mathbf{Q}}, \mathbf{W}$) depend solely on $D_k$.
We therefore partition each head into $P_v{=}2$ disjoint 64-row value slices ($32\,\text{KiB}$ FP32 state per worker; 4 ZMM registers per solve row; \Cref{fig:dataflow}a, right), exposing $H P_v{=}64$ concurrent AMX workers with zero matrix inversion.
Adhering to P1, each worker maintains a private $W{=}8$ preparation buffer inside its $2\,\text{MiB}$ L2, trading modest replicated AVX-512 work for zero cross-core synchronization and L2-local AMX execution.

\subsection{Decode: Fused Sequential Whole-Head Execution}
\label{sec:design-decode}

In batched decode ($L{=}1$), updating each head's $64\,\text{KiB}$ state takes tens of microseconds, leaving GPU's three-kernel, $K{=}4$ sliced pipeline dominated by software barriers, duplicated preparation, and buffer staging (\Cref{eq:dec-delta}).
Because a core's private L2 comfortably holds one head's $64\,\text{KiB}$ state, $1.5\,\text{KiB}$ convolution history, and token vectors, \texttt{FuseRow1} cancels intra-head slicing ($K{=}1$) and maps each (request, head) pair sequentially to one owner core (P1).
We vertically fuse all four stages of \Cref{sec:kda-math} into a single parallel region (\Cref{fig:dataflow}b, right), running short convolution with SiLU, gating and $L_2$ normalization, the recurrence of \Cref{eq:kda-step1,eq:kda-step2}, and full-width gated RMSNorm on that owner core.
Keeping all $D_v{=}128$ channels together removes the cross-slice RMSNorm reduction barrier, eliminating two software barriers, $4\times$ duplicated prep, and staging ($T_{\text{buf}}{\to}T_{\text{reg}}$).

Unlike dense projections where batched requests share weights, every decode request owns an independent state $\mathbf{S}_{n,h}$, offering zero cross-request state reuse for AMX.
Accordingly, \texttt{FuseRow1} runs purely on AVX-512: each contiguous $D_k{=}128$ FP32 state row ($512\,\text{B}$) loads once into 8 ZMM registers to complete decay, prediction, delta update, and readout before a single writeback (\Cref{app:impl}).
Multi-core parallelism scales across the $B H$ independent (request, head) tasks, saturating typical CPU core counts at $B \ge 2$ while retaining whole-head execution at $B{=}1$ to keep RMSNorm barrier-free.

%% file: sections/04_evaluation.tex
\section{Evaluation}
\label{sec:eval}

\begin{figure*}[t]
  \centering
  \includegraphics[width=\textwidth]{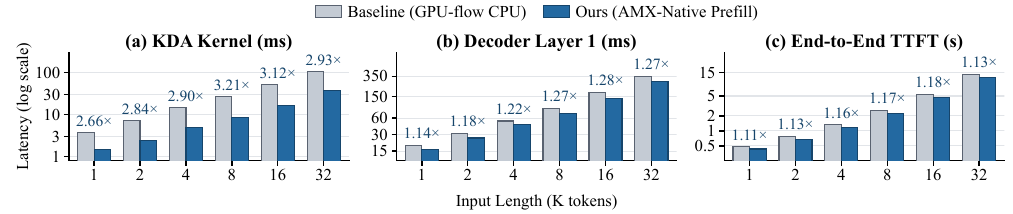}
  \vspace{-6pt}
  \caption{Single-request prefill latency (log-scale y-axis) comparing the GPU-flow CPU baseline against our AMX-native prefill kernel on 64 Xeon AMX cores across $1\text{K}\text{--}32\text{K}$ tokens: (a)~KDA kernel, (b)~inclusive decoder layer~1, and (c)~end-to-end TTFT.}
  \label{fig:prefill-speedup}
\end{figure*}

Our evaluation validates whether our AMX-native KDA designs eliminate the GPU-to-CPU inversions analyzed in \Cref{sec:analysis} and translate kernel speedups into layer- and model-level gains.
We organize the evaluation into four parts:
end-to-end prefill performance across sequence lengths (\Cref{sec:eval-prefill}),
prefill mechanism ablations (\Cref{sec:eval-ablation}),
batched decode performance (\Cref{sec:eval-decode}),
and multi-core scaling across physical core budgets (\Cref{sec:eval-scaling}).

\subsection{Experimental Setup}
\label{sec:eval-setup}

\textbf{Hardware and model.}
All experiments run on a single NUMA node of the Xeon 6982P-C AMX server from \Cref{sec:amx-vs-gpu}, pinned to 64 physical cores by default and swept across 32--80 cores in \Cref{sec:eval-scaling}.
We evaluate single-rank BF16 inference on \texttt{Kimi-Linear-48B-A3B-Instruct}~\cite{kimi2025linear} with $H{=}32$, $D_k{=}D_v{=}128$, and 20 KDA layers interleaved with full attention and sparse MoE.

\textbf{Implementation and baselines.}
We integrate all baselines and AMX-native kernels as C++ extensions using AVX-512 and AMX intrinsics~\cite{intel2024amxintrinsics} inside SGLang v0.5.23~\cite{zheng2024sglang}, sharing identical weights, projections, and MoE/GEMM paths across variants.
The baselines directly port SGLang v0.5.23's GPU KDA dataflows~\cite{sglang2026fla,fla2026} to CPUs with vectorized C++/AMX execution, implementing the $C{=}64$ three-stage chunk graph for prefill (\Cref{sec:analysis-tax,sec:analysis-mem}) and the three-kernel $K{=}4$ sliced pipeline for decode (\Cref{sec:analysis-decode}).
For evaluation, \texttt{+Chunk-Serial} denotes the \Cref{sec:design-prefill} backbone, \texttt{+Value-Split} adds \Cref{sec:design-valpar} for full prefill, and \texttt{FuseRow1} denotes our decode kernel (\Cref{sec:design-decode}).

\textbf{Workloads and metrics.}
We construct controlled prompts from ServeGen token sequences~\cite{xiang2025servegen} with prefix caching and chunked prefill disabled.
For prefill, we sweep single-request input lengths $L \in \{1\text{K}, 2\text{K}, 4\text{K}, 8\text{K}, 16\text{K}, 32\text{K}\}$ with single-token output, measuring latency at the KDA recurrence kernel, inclusive KDA decoder layer~1, full-model forward, and end-to-end TTFT.
For decode, we sweep batch sizes $B \in \{1, 2, 4, 8, 16\}$ with 128-token prompts and 64 generated tokens under per-call cold-cache flushing, measuring the complete C++ KDA decode kernel and cache-hook-excluded inclusive decoder layer~1 across the 63 pure decode steps.
All evaluated variants achieve $100\%$ output token-ID parity.

\subsection{Prefill Performance}
\label{sec:eval-prefill}

\Cref{fig:prefill-speedup} compares prefill latency on a log scale between our full AMX-native kernel (\texttt{+Value-Split}) and the GPU-flow CPU baseline across $1\text{K}\text{--}32\text{K}$ tokens.

\textbf{Kernel-level performance.}
At the KDA recurrence kernel boundary (\Cref{fig:prefill-speedup}a), our design achieves $2.66\text{--}3.21\times$ speedup over the baseline, with a $2.94\times$ geometric mean (GM).
Speedup climbs steadily from $2.66\times$ at 1K to a peak of $3.21\times$ at 8K ($27.70 \to 8.48\,\text{ms}$), and sustains $3.12\times$ at 16K ($53.88 \to 16.62\,\text{ms}$) and $2.93\times$ at 32K ($109.32 \to 37.10\,\text{ms}$).
This widening advantage through 8K--16K reflects our design keeping intermediate state inside private L2 while the baseline's sequence-linear staging spills onto DDR5, a trend we dissect further in \Cref{sec:eval-ablation}.

\textbf{Layer-level and end-to-end performance.}
At inclusive decoder layer~1 (\Cref{fig:prefill-speedup}b), kernel savings translate into $1.14\text{--}1.28\times$ layer speedup ($1.23\times$ GM), peaking at $1.28\times$ at 16K ($176.7 \to 135.4\,\text{ms}$) and holding $1.27\times$ at both 8K and 32K.
At the end-to-end serving level (\Cref{fig:prefill-speedup}c), the 20 KDA operators represent $24.2\%\text{--}30.4\%$ of baseline forward time, so kernel gains yield $1.11\text{--}1.18\times$ TTFT speedup ($1.14\times$ GM), cutting TTFT from $2.60$ to $2.21\,\text{s}$ at 8K and from $5.45$ to $4.60\,\text{s}$ at 16K while tracking full-model forward latency within $1\%$.
At 32K, quadratic full-attention layers claim a larger share of model time, shrinking KDA's share from $30.1\%$ to $25.1\%$ and naturally tapering TTFT speedup to $1.13\times$ ($13.62 \to 11.72\,\text{s}$).

\subsection{Prefill Ablation}
\label{sec:eval-ablation}

\begin{figure}[t]
  \centering
  \includegraphics[width=\columnwidth]{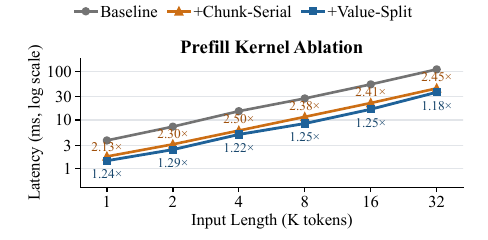}
  \vspace{-8pt}
  \caption{Kernel-level prefill ablation in latency (ms, log-scale y-axis) on 64 cores ($B{=}1$), stepping from Baseline to \texttt{+Chunk-Serial} (\Cref{sec:design-prefill}) and \texttt{+Value-Split} (\Cref{sec:design-valpar}). Numbers denote adjacent-step speedups (orange: Baseline$\to$\texttt{+Chunk-Serial}; blue: \texttt{+Chunk-Serial}$\to$\texttt{+Value-Split}).}
  \label{fig:prefill-ablation}
\end{figure}

\Cref{fig:prefill-ablation} isolates the kernel-level latency reduction of our two prefill design stages across $1\text{K}\text{--}32\text{K}$ tokens.

\textbf{Mechanism-level breakdown.}
Replacing the GPU chunk graph with \texttt{+Chunk-Serial} (\Cref{sec:design-prefill}) delivers the primary $2.13\text{--}2.50\times$ speedup across all lengths, cutting 16K kernel latency from $53.88$ to $22.33\,\text{ms}$.
Controlled breakdowns confirm that eliminating matrix inversion and $O(L)$ staging drives this gain rather than parameter tuning: keeping chunk size fixed at $C{=}64$ already achieves $1.87\text{--}2.50\times$, whereas shrinking $C$ from 64 to 32 adds a modest $0.99\text{--}1.07\times$ and the $W{=}8$ L2 window contributes $1.05\times$ GM across lengths.
Adding sync-free \texttt{+Value-Split} (\Cref{sec:design-valpar}) yields another $1.18\text{--}1.29\times$ speedup ($1.24\times$ GM) by saturating all 64 cores with private L2 preparation and zero synchronization.

\textbf{Explaining the rise-then-fall trend.}
\Cref{fig:prefill-ablation} explains why total prefill speedup rises from $2.66\times$ at 1K to $3.21\times$ at 8K before tapering to $2.93\times$ at 32K across three distinct regimes.
At short prompts of 1K--2K, fixed thread-dispatch overhead weighs more heavily on our kernel's sub-$2.5\,\text{ms}$ runtime, while the baseline's $92\text{--}184\,\text{MB}$ staging buffers still fit mostly inside the $504\,\text{MiB}$ L3.
From 4K to 16K, dispatch overhead amortizes as baseline staging grows from $368\,\text{MB}$ to over $1.4\,\text{GB}$ and spills onto DDR5, widening \texttt{+Chunk-Serial}'s advantage to $2.38\text{--}2.50\times$ and lifting total speedup above $3.1\times$.
At 32K, \texttt{+Chunk-Serial} retains its full $2.45\times$ gain, but \texttt{+Value-Split}'s incremental speedup narrows from $1.25\times$ to $1.18\times$: raw activations across 32 heads reach ${\sim}1.1\,\text{GB}$, overflow L3 onto DDR5, and cause sibling workers' duplicated $D_k$-side reads to contend for shared memory bandwidth.

\subsection{Decode Performance}
\label{sec:eval-decode}

\begin{figure}[t]
  \centering
  \includegraphics[width=\columnwidth]{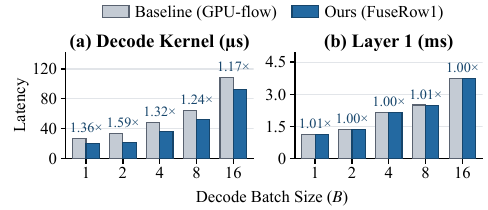}
  \vspace{-8pt}
  \caption{Per-step batched decode latency (linear-scale y-axis) comparing the GPU-flow baseline against \texttt{FuseRow1} on 64 cores across $B{=}1\text{--}16$ for (a)~the complete C++ KDA decode kernel and (b)~inclusive decoder layer~1.}
  \label{fig:decode-speedup}
\end{figure}

\Cref{fig:decode-speedup} compares per-step batched decode latency across $B{=}1\text{--}16$ for \texttt{FuseRow1} versus the GPU-flow baseline.

\textbf{Kernel-level performance.}
At the complete C++ KDA decode kernel boundary (\Cref{fig:decode-speedup}a), \texttt{FuseRow1} consistently outperforms the GPU-flow baseline across all batch sizes, delivering $1.17\text{--}1.59\times$ speedup ($1.33\times$ GM).
Speedup reaches $1.36\times$ at $B{=}1$ ($27.3 \to 20.0\,\mu\text{s}$), peaks at $1.59\times$ at $B{=}2$ ($33.4 \to 21.0\,\mu\text{s}$), and sustains $1.32\times$ at $B{=}4$, $1.24\times$ at $B{=}8$, and $1.17\times$ at $B{=}16$ ($108.4 \to 92.9\,\mu\text{s}$, saving $15.4\,\mu\text{s}$ per step).
Eliminating GPU's two cross-stage barriers and $4\times$ duplicated preparation drives these gains (batch-size trend analyzed in \Cref{app:decode-variation}).

\textbf{Layer-level performance.}
At inclusive decoder layer~1 (\Cref{fig:decode-speedup}b), the optimized C++ KDA kernel represents only $2.26\%\text{--}2.85\%$ of baseline layer latency ($4.03\%\text{--}6.38\%$ including framework dispatch), keeping observed layer speedup near unity ($1.002\text{--}1.012\times$ across $1.11\text{--}3.76\,\text{ms}$) in line with Amdahl's law since projections and sparse MoE dominate decode time.

\subsection{Core-Budget Scaling}
\label{sec:eval-scaling}

\begin{figure}[t]
  \centering
  \includegraphics[width=\columnwidth]{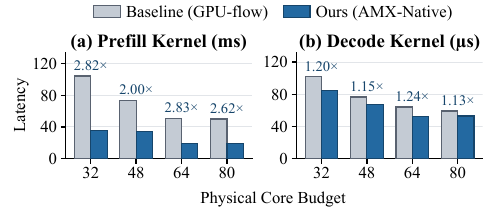}
  \vspace{-8pt}
  \caption{Kernel-level scaling across 32, 48, 64, and 80 physical cores (linear-scale y-axis): (a)~16K prefill KDA kernel ($B{=}1$) and (b)~batched decode KDA kernel ($B{=}8$).}
  \label{fig:core-scaling}
\end{figure}

Replacing GPU's expanded parallelism with coarser whole-head and value-split tasks, \Cref{fig:core-scaling} evaluates kernel scaling across $P \in \{32, 48, 64, 80\}$ physical cores.

\textbf{Prefill kernel scaling.}
At 16K single-request prefill (\Cref{fig:core-scaling}a), our kernel outperforms the GPU-flow baseline by $2.00\text{--}2.83\times$ across all core counts while scaling up to its 64-task concurrency ceiling ($H P_v{=}64$).
Latency falls by nearly $2\times$ from $35.0\,\text{ms}$ at 32 cores to $18.5\,\text{ms}$ at 64 cores as per-core load drops from two tasks to one.
Because 64 indivisible tasks cannot evenly divide 48 cores, two-task stragglers hold 48-core latency at $34.7\,\text{ms}$, while 80 cores plateau at $18.7\,\text{ms}$ with 16 cores idle.
Crucially, even at 80 cores where GPU's expanded chunk graph exposes far more than 80 tasks, our 64-task kernel still runs $2.62\times$ faster ($18.7$ vs.\ $50.0\,\text{ms}$), confirming that eliminating compute and memory taxes outweighs raw task multiplicity.

\textbf{Decode kernel scaling.}
At batched decode $B{=}8$ (\Cref{fig:core-scaling}b), \texttt{FuseRow1} scales cleanly from 32 to 64 cores, cutting latency by $1.64\times$ from $85.0\,\mu\text{s}$ through $66.9\,\mu\text{s}$ (48 cores) down to $51.8\,\mu\text{s}$ (64 cores) before plateauing at $53.0\,\mu\text{s}$ on 80 cores.
Across all core budgets, our whole-head kernel remains $1.13\text{--}1.24\times$ faster than the GPU-flow baseline, confirming that removing cross-stage barriers and duplicated preparation outweighs finer intra-head slicing even at 80 cores (\Cref{app:decode-variation}).

%% file: sections/05_related_work.tex
\section{Related Work}
\label{sec:related}

\textbf{Linear attention and GPU kernel co-design.}
Linear attention and fast-weight models replace growing KV caches with fixed-size recurrent states~\cite{katharopoulos2020linear,schlag2021fastweights}, and recent gated delta-rule variants~\cite{yang2024gla,yang2024deltanet,yang2025gdn} have matured into production architectures represented by Kimi Delta Attention (KDA)~\cite{kimi2025linear}.
As prior hardware-aware softmax and sparse attention kernels demonstrate~\cite{dao2022flashattention,dao2024flashattention2,shah2024flashattention3,zadouri2026flashattention4,ye2025flashinfer,yuan2025nsa,yan2026fsa}, translating asymptotic savings into real latency gains requires co-designing the kernel dataflow with the target hardware.
Along this line, GPU KDA kernels in FLA, SGLang, and FlashKDA~\cite{fla2026,sglang2026fla,moonshot2026flashkda} achieve high Tensor Core utilization through chunkwise matrix inversion, multi-stage HBM staging, and intra-head slicing.
While these GPU designs provide valuable algorithmic and systems foundations, AMX CPUs differ fundamentally in core count, private cache hierarchy, memory bandwidth, and synchronization cost; our work analyzes why those GPU parallelization choices invert on AMX CPUs and reconstructs exact KDA execution around AMX-native dataflows.

\textbf{AMX-accelerated LLM inference on CPUs.}
Rising matrix-compute throughput in modern server CPUs has driven growing interest in CPU and CPU--GPU cooperative LLM inference, spanning serving systems such as PowerInfer, Fiddler, NEO, KTransformers, Chorus, and InfAMAX~\cite{song2024powerinfer,kamahori2025fiddler,jiang2025neo,chen2025ktransformers,chen2026chorus,ryu2026infamax}.
At the kernel layer, oneDNN~\cite{onednn2026} and \texttt{llama.cpp}~\cite{llamacpp2026} provide general-purpose AMX GEMM and operator backends, SparAMX~\cite{abouelhamayed2025sparamx} and SMEPilot~\cite{chen2026smepilot} optimize compressed and sparse matrix primitives on AMX and SME, and NoMAD-Attention~\cite{zhang2024nomad} and CACPU~\cite{lau2026cacpu} accelerate CPU softmax attention.
However, these works target stateless GEMM projections or read-only KV-cache softmax attention.
In contrast, KDA poses a fundamentally different stateful problem: each head continuously updates a persistent recurrent state under causal token-to-token dependencies, tightly coupling vector gating, normalization, and delta-rule updates with dense matrix multiplications.
Our work addresses this missing kernel layer above AMX GEMM primitives, complementing CPU and CPU--GPU serving engines for production KDA models.

%% file: sections/06_conclusion.tex
\section{Conclusion}
\label{sec:conclusion}

Directly porting GPU KDA kernel designs onto AMX CPUs incurs severe latency overhead because GPU parallelization strategies invert under CPU core counts, private L2 caches, DDR5 bandwidth, and software barriers.
Through analytical modeling and profiling, we traced this gap to three architectural taxes: prefill compute overhead from explicit matrix inversion, prefill memory traffic from off-chip staging, and decode barrier overhead from intra-head slicing.
We redesigned KDA around whole-head private-L2 locality, pairing head-owned chunk-serial recurrence with sync-free value-dimension parallelism for prefill and fused sequential whole-head execution for decode.
On 64-core Xeon serving of Kimi Linear 48B-A3B, our kernels achieve $2.66\text{--}3.21\times$ prefill-kernel ($1.14\text{--}1.28\times$ layer; $1.11\text{--}1.18\times$ TTFT) and $1.17\text{--}1.59\times$ decode-kernel speedups over GPU-flow baselines with $100\%$ token parity.

%% file: sections/99_appendix.tex
\section{Complete KDA Layer Specification and Chunk Derivation}
\label{app:chunk-deriv}

\Cref{alg:kda-block} specifies the full per-head KDA layer forward pass, including the causal four-tap short convolution ($W_{\text{conv}}{=}4$) with SiLU, learnable log-decay parameters $(A_{\log}, \mathbf{b}_{dt})$, sigmoid activation $\sigma(\cdot)$, $L_2$ normalization, and gated RMSNorm.

\begin{algorithm}[h]
\caption{Complete KDA Inference Forward Pass (per head).}
\label{alg:kda-block}
\begin{algorithmic}[1]
\small
\STATE \textbf{Input:} Projected $\mathbf{Q}_{\text{in}}, \mathbf{K}_{\text{in}}, \mathbf{V}_{\text{in}}$, raw gates $\mathbf{g}_{\text{raw}}, \boldsymbol{\beta}_{\text{raw}}, \mathbf{g}_{\text{norm}}$, conv history $\mathbf{H}_{\text{conv}}$ ($3$ tokens), recurrent state $\mathbf{S} \in \mathbb{R}^{D_v \times D_k}$.
\STATE \textbf{Short conv \& SiLU:} $(\mathbf{Q}, \mathbf{K}, \mathbf{V}) \leftarrow \operatorname{SiLU}(\operatorname{Conv1d}_{W_{\text{conv}}=4}(\mathbf{Q}_{\text{in}}, \mathbf{K}_{\text{in}}, \mathbf{V}_{\text{in}}; \mathbf{H}_{\text{conv}}))$; update $\mathbf{H}_{\text{conv}}$.
\STATE \textbf{Gates \& norm:} $\mathbf{g}_t \leftarrow -\exp(A_{\log})\operatorname{softplus}(\mathbf{g}_{\text{raw},t} + \mathbf{b}_{dt})$, $\boldsymbol{\alpha}_t \leftarrow \exp(\mathbf{g}_t)$, $\beta_t \leftarrow \sigma(\beta_{\text{raw},t})$; $\mathbf{k}_t \leftarrow \operatorname{L2Norm}(\mathbf{k}_t)$, $\mathbf{q}_t \leftarrow \operatorname{L2Norm}(\mathbf{q}_t) / \sqrt{D_k}$.
\IF{\textbf{Prefill} ($L > 1$, chunk size $C$)}
  \FOR{each chunk of $m \le C$ tokens}
    \STATE Compute $\mathbf{X}, \mathbf{Y}$ (\Cref{eq:chunk-xy}), solve $\mathbf{A}\boldsymbol{\Delta}{=}\mathbf{R}$ (\Cref{eq:chunk-solve}), emit $\mathbf{O}_c$ and update $\mathbf{S}$ (\Cref{eq:chunk-out}).
  \ENDFOR
\ELSE[\textbf{Decode} ($L = 1$)]
  \STATE Update $\mathbf{S}$ and compute $\mathbf{o}_t$ in one step via \Cref{eq:kda-step1,eq:kda-step2}.
\ENDIF
\STATE \textbf{Output norm:} $\mathbf{o}_{\text{out},t} \leftarrow \operatorname{RMSNorm}(\mathbf{o}_t) \odot \sigma(\mathbf{g}_{\text{norm},t})$.
\end{algorithmic}
\end{algorithm}

\textbf{Chunk derivation.}
Write $\boldsymbol{\alpha}_{1:i}=\mathbf{c}_i=\boldsymbol{\alpha}_1\odot\cdots\odot\boldsymbol{\alpha}_i$ ($\odot$: Hadamard product) for cumulative decays from chunk start to local token $i$, decayed rows $\bar{\mathbf{K}}_{i,:}=(\mathbf{k}_i\odot \mathbf{c}_i)^\top$, $\bar{\mathbf{Q}}_{i,:}=(\mathbf{q}_i\odot \mathbf{c}_i)^\top$, and carried keys $\mathbf{k}_{j\to i}=\mathbf{k}_j\odot\boldsymbol{\alpha}_{j+1}\odot\cdots\odot\boldsymbol{\alpha}_i$.
Then $A_{ij}=\beta_i \mathbf{k}_i^\top \mathbf{k}_{j\to i}$ ($j<i$, $A_{ii}=1$), $(\mathbf{A}_{\text{qk}})_{ij}=\mathbf{q}_i^\top \mathbf{k}_{j\to i}$ ($j\le i$), $\mathbf{D}_\beta=\operatorname{diag}(\beta_1,\dots,\beta_m)$, and $\mathbf{W}_{j,:}=\mathbf{k}_{j\to m}^\top$.
Unrolling \Cref{eq:kda-step1,eq:kda-step2} after token $i$ separates the decayed incoming state from within-chunk outer-product writes:
\begin{equation}
  \mathbf{S}_i = \mathbf{S}_{\text{in}}\operatorname{diag}(\boldsymbol{\alpha}_{1:i}) + \sum_{j=1}^i \boldsymbol{\delta}_j \mathbf{k}_{j\to i}^\top.
\end{equation}
Before writing token $i$, predicting with $\mathbf{k}_i$ gives
\begin{equation}
  \hat{\mathbf{v}}_i = \mathbf{S}_{\text{in}}(\mathbf{k}_i \odot \boldsymbol{\alpha}_{1:i}) + \sum_{j<i} \boldsymbol{\delta}_j \langle \mathbf{k}_i, \mathbf{k}_{j\to i} \rangle.
\end{equation}
Substituting $\hat{\mathbf{v}}_i$ into $\boldsymbol{\delta}_i = \beta_i(\mathbf{v}_i - \hat{\mathbf{v}}_i)$ yields
\begin{equation}
  \boldsymbol{\delta}_i + \sum_{j<i} \beta_i \langle \mathbf{k}_i, \mathbf{k}_{j\to i}\rangle \boldsymbol{\delta}_j = \beta_i\!\left(\mathbf{v}_i - \mathbf{S}_{\text{in}}(\mathbf{k}_i\odot\boldsymbol{\alpha}_{1:i})\right).
\end{equation}
Stacking $\boldsymbol{\delta}_i^\top$ as rows yields the chunkwise recurrence
\begin{align}
  \mathbf{X} &= \bar{\mathbf{K}} \mathbf{S}_{\text{in}}^\top, \quad \mathbf{Y} = \bar{\mathbf{Q}} \mathbf{S}_{\text{in}}^\top, \label{eq:chunk-xy} \\
  \mathbf{A}\boldsymbol{\Delta} &= \mathbf{R} \triangleq \mathbf{D}_\beta(\mathbf{V}_c - \mathbf{X}), \label{eq:chunk-solve} \\
  \mathbf{O}_c &= \mathbf{Y} + \mathbf{A}_{\text{qk}}\boldsymbol{\Delta}, \quad \mathbf{S}_{\text{out}} = \mathcal{F}_c(\mathbf{S}_{\text{in}}) + \boldsymbol{\Delta}^\top \mathbf{W}, \label{eq:chunk-out}
\end{align}
where $\mathcal{F}_c(\mathbf{S}_{\text{in}}) = \mathbf{S}_{\text{in}}\operatorname{diag}(\mathbf{c}_m)$.
Because $\mathbf{A}$ is unit lower-triangular, $\mathbf{A}^{-1}$ (denoted $\mathbf{M}$ in \Cref{fig:inverse-decoupling}) exists, giving the GPU inverse decoupling $\mathbf{U} = \mathbf{A}^{-1}(\mathbf{D}_\beta\mathbf{V}_c)$, $\mathbf{Z} = \mathbf{A}^{-1}(\mathbf{D}_\beta\bar{\mathbf{K}})$, and $\boldsymbol{\Delta} = \mathbf{U} - \mathbf{Z}\mathbf{S}_{\text{in}}^\top$.

\begin{figure}[!htbp]
  \centering
  \input{figures/chunk_unroll_compact}\hfill
  \input{figures/inverse_decoupling}
\end{figure}

\clearpage
\section{AMX Microkernel Implementation Details}
\label{app:impl}

\textbf{Register-resident forward substitution (\texttt{+Chunk-Serial}).}
To avoid explicit matrix inversion $\mathbf{A}^{-1}$, each chunk solves \Cref{eq:chunk-fwd} directly over rows $r{=}1,\dots,m$ ($m \le C{=}32$).
At $D_v{=}128$ (or $64$ per value worker in \texttt{+Value-Split}), each row $\boldsymbol{\delta}_r^\top$ spans 8 (or 4) 512-bit AVX-512 ZMM registers: we keep the active row register-resident while broadcasting scalar couplings $A_{r,j}$ ($j{<}r$) into fused multiply-subtracts, eliminating intermediate writebacks and exposing 8 independent FMA chains.
At $C{=}32$, $\boldsymbol{\Delta}$ occupies $16\,\text{KiB}$ ($4$ cache lines per visited L1D set vs.\ $12$-way associativity), avoiding the L1D set conflicts that appear at $C{=}128$, while total per-head scratch fits in $170.5\,\text{KiB}$ (or ${\sim}244\,\text{KiB}$ under bounded $W{=}8$ preparation windows) alongside the $64\,\text{KiB}$ FP32 state inside one core's $2\,\text{MiB}$ private L2.

\textbf{Fused SIMD-to-AMX operand production.}
Generic GEMM packing begins with an already materialized matrix~\cite{goto2008gemm}; our AVX-512 producers fuse KDA's mathematical transformations with AMX's physical BF16/VNNI layout across the three AMX BRGEMM shapes $(64,64,128)$, $(32,64,32)$, and $(64,128,32)$ (verified via JIT disassembly to emit \texttt{tdpbf16ps}):
\begin{itemize}
  \item \emph{Weighted keys and queries}: Decay products $\bar{\mathbf{K}}, \bar{\mathbf{Q}}$ are computed in vector registers and emitted directly as BF16 while keeping FP32 normalized vectors live for $\mathbf{A}, \mathbf{A}_{\text{qk}}$. At $C{=}32, D_k{=}128$, this eliminates a $32\,\text{KiB}$ FP32 intermediate table and $64\,\text{KiB}$ of local write/read traffic per chunk/head.
  \item \emph{Block-transposed state and corrections}: Canonical FP32 memory $\mathbf{S}[r,d]$ stores value rows contiguously, whereas \Cref{eq:chunk-xy} requires $\mathbf{S}^\top$. Loading contiguous $16\times 16$ FP32 blocks, transposing in AVX-512 registers, and emitting BF16 avoids scattered column loads and an intermediate FP32 transpose. The identical producer serves $\boldsymbol{\Delta}^\top$ in the outgoing update.
  \item \emph{Paired-BF16 reverse-scanned end keys}: AMX's BF16 $B$-operand pairs adjacent reduction elements of $\mathbf{W}$ ($W_{1,1}, W_{2,1}, W_{1,2}, W_{2,2},\dots$). A reverse decay scan computes neighboring rows $(\mathbf{k}_m, \mathbf{k}_{m-1}\odot\boldsymbol{\alpha}_m, \dots)$ in registers and emits paired BF16 directly, bypassing a subsequent layout pass.
\end{itemize}

\textbf{One-token decode execution (\texttt{FuseRow1}).}
One-token decode has no within-chunk triangular system, and value rows are completely independent.
Within a single barrier-free OpenMP region (one owner core per request--head pair), \Cref{alg:decode} executes causal short convolution with SiLU, gating and $L_2$ normalization, register-resident row-wise recurrence, and full-width gated RMSNorm across all $D_v{=}128$ channels.
Each contiguous 128-element FP32 row of $\mathbf{S}$ ($512\,\text{B}$) loads once into 8 AVX-512 ZMM registers to complete decay, prediction, delta write, and readout before a single writeback.

\begin{algorithm}[ht]
\caption{One-token CPU decode (\texttt{FuseRow1}): single-region whole-head execution.}
\label{alg:decode}
\begin{algorithmic}[1]
\FOR{\textbf{each} request/head in parallel ($1\text{ core} = 1\text{ head}$)}
  \STATE Run 4-tap causal short conv + SiLU; update conv history
  \STATE Normalize $\mathbf{q}, \mathbf{k}$; compute retention gate $\boldsymbol{\alpha}$ and write strength $\beta$ once
  \FOR{\textbf{each} value coordinate $r = 1,\dots,D_v$}
    \STATE Load $\mathbf{s} \leftarrow \mathbf{S}[r,:]$ into 8 AVX-512 ZMM registers ($512\,\text{B}$)
    \STATE $\mathbf{s} \leftarrow \mathbf{s} \odot \boldsymbol{\alpha}^\top$; \quad $\hat{v}_r \leftarrow \mathbf{s} \cdot \mathbf{k}$; \quad $\delta_r \leftarrow \beta(v_r - \hat{v}_r)$
    \STATE $\mathbf{s} \leftarrow \mathbf{s} + \delta_r \mathbf{k}^\top$; \quad $o_r \leftarrow \mathbf{s} \cdot \mathbf{q}$
    \STATE Store updated $\mathbf{S}[r,:] \leftarrow \mathbf{s}$ and output coordinate $o_r$
  \ENDFOR
  \STATE Apply full-width gated RMSNorm across $\mathbf{o} \in \mathbb{R}^{D_v}$
\ENDFOR
\end{algorithmic}
\end{algorithm}

\section{Decode Speedup Variation and Mechanism Breakdown}
\label{app:decode-variation}

\textbf{Batch-size variation ($B{=}1\text{--}16$ on 64 cores).}
In \Cref{fig:decode-speedup}a, \texttt{FuseRow1}'s speedup rises from $1.36\times$ at $B{=}1$ ($27.3 \to 20.0\,\mu\text{s}$) to a peak of $1.59\times$ at $B{=}2$ ($33.4 \to 21.0\,\mu\text{s}$) before tapering smoothly to $1.17\times$ at $B{=}16$ ($108.4 \to 92.9\,\mu\text{s}$).
At $B{=}2$, $B H{=}64$ whole-head tasks reach the exact concurrency inflection point on 64 cores: \texttt{FuseRow1} activates all 64 cores while keeping the critical worker at one head ($20.0 \to 21.0\,\mu\text{s}$), whereas the GPU-flow baseline's critical worker doubles from two to four value slices ($27.3 \to 33.4\,\mu\text{s}$).
For $B \ge 4$, per-head cold-DRAM read--write state traffic ($128\,\text{KiB}$ per head across $32B$ heads) scales linearly with $B$ and progressively dilutes the fixed fusion savings ($15.4\,\mu\text{s}$ saved at $B{=}16$), matching \Cref{eq:dec-delta}.

\textbf{Core-budget variation ($P{=}32\text{--}80$ at $B{=}8$).}
In \Cref{fig:core-scaling}b, the non-monotonic relative speedup across core counts ($1.20\times$, $1.15\times$, $1.24\times$, and $1.13\times$ at 32, 48, 64, and 80 cores) reflects the step-function task granularity of 256 whole-head tasks versus the baseline's 1,024 quarter-head recurrence slices.
Under \texttt{FuseRow1}, the critical worker executes 8, 6, 4, and 4 heads at 32, 48, 64, and 80 cores, respectively, whereas the baseline executes 32, 22, 16, and 13 slices (equivalent to 8, 5.5, 4, and 3.25 heads).
At 48 and 80 cores, finer slicing balances remainders slightly better and narrows the relative margin; at 64 cores, both schedules divide evenly and stage-fusion savings peak at $1.24\times$.
Even at 80 cores, where 16 critical workers still execute 4 heads under \texttt{FuseRow1}, eliminating cross-stage barriers and duplicated preparation preserves a $1.13\times$ net speedup ($53.0$ vs.\ $59.2\,\mu\text{s}$).

\textbf{Mechanism counterfactuals ($B{=}8$ on 64 cores).}
Controlled in-process counterfactuals isolate each decode mechanism's contribution: fusing the three parallel regions into one yields the dominant saving ($+15.1\,\mu\text{s}$, $1.14\times$), deduplicating $4\times$ per-head preparation adds $+3.6\,\mu\text{s}$ ($1.03\times$), and row-wise register residency stays essentially neutral ($0.99\times$) once cold-DRAM state transfers mask L1 scratch accesses.

%% file: figures/chunk_unroll_compact.tex
\begin{minipage}[t]{3.25in}
  \vspace{0pt}\centering
  \includegraphics{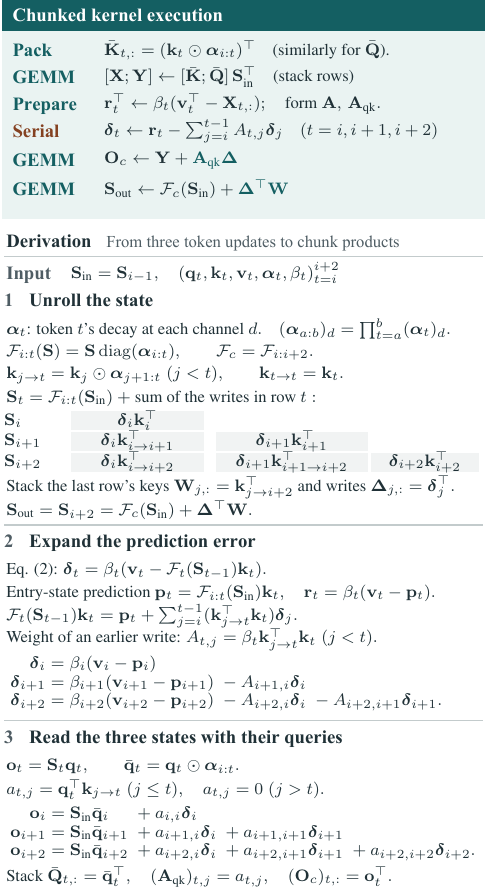}
  \caption{Chunked kernel execution. The three-token example shows which state products become GEMMs and which writes must be solved in token order.}
  \label{fig:chunk-unroll-compact}
\end{minipage}%

%% file: figures/inverse_decoupling.tex
\begin{minipage}[t]{3.25in}
  \vspace{0pt}\centering
  \includegraphics{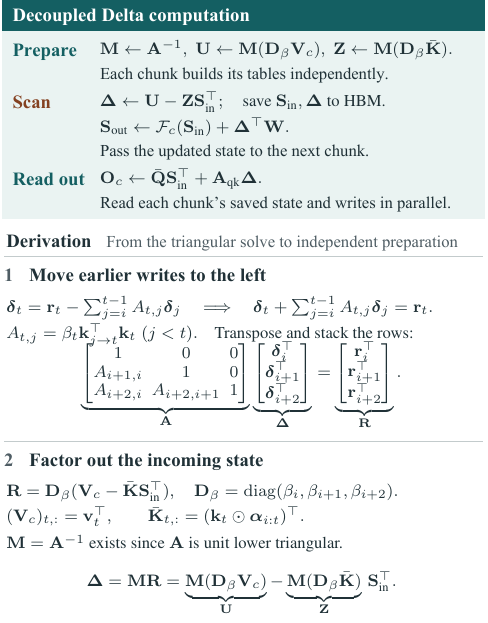}
  \caption{Decoupled Delta computation. Factoring the triangular solve separates chunk-local preparation from the update that depends on $\mathbf{S}_{\text{in}}$.}
  \label{fig:inverse-decoupling}
\end{minipage}%